\documentclass[aps,prl,reprint,10pt,superscriptaddress,nofootinbib,floatfix]{revtex4-2}

\usepackage{amsmath,amssymb,bm}
\usepackage{graphicx}
\usepackage[caption=false,font=footnotesize,labelfont=normalfont]{subfig}
\usepackage{array}[=2016-10-06]
\usepackage{longtable}[=2020-01-07]
\usepackage{booktabs,calc}
\usepackage{etoolbox}
\makeatletter
\appdef\@mkpream@relax{\let\@endpbox\relax}
\makeatother
\usepackage{xcolor}
\usepackage{microtype}
\usepackage{hyperref}
\graphicspath{{./}}
\hypersetup{colorlinks=true,linkcolor=blue!50!black,citecolor=blue!50!black,
urlcolor=blue!50!black}
\setcitestyle{numbers,square,comma,sort&compress}
\makeatletter
\patchcmd{\NAT@citexnum}{\def@NAT@last@yr{\@citea}}
  {\def@NAT@last@yr{--\NAT@penalty}}
  {}{\PackageError{manuscript}{Citation-range patch failed}{Check natbib compatibility.}}
\makeatother

\newcommand{\KS}{\mathrm{KS}}
\newcommand{\QP}{\mathrm{QP}}

\InputIfFileExists{tex/supplement_labels.aux}{}{\input{tex/supplement_numbers.tex}}
\begin{document}
\title{Quasiparticle Electronic Structure in Large Complex Solids from Learned Real-Space Dynamical $GW$ Self-Energies}

\author{Si-Yu Wang}
\affiliation{Key Laboratory of Computational Physical Sciences (Ministry of Education), State Key Laboratory of Surface Physics, Department of Physics, Fudan University, Shanghai 200433, China}
\author{Xin-Gao Gong}
\affiliation{Key Laboratory of Computational Physical Sciences (Ministry of Education), State Key Laboratory of Surface Physics, Department of Physics, Fudan University, Shanghai 200433, China}
\affiliation{Hefei National Laboratory, Hefei 230088, China}
\author{Ji-Hui Yang}
\thanks{Corresponding author: jhyang04@fudan.edu.cn}
\affiliation{Key Laboratory of Computational Physical Sciences (Ministry of Education), State Key Laboratory of Surface Physics, Department of Physics, Fudan University, Shanghai 200433, China}
\affiliation{Hefei National Laboratory, Hefei 230088, China}

\begin{abstract}

The $GW$ approximation captures many-body corrections through a nonlocal, frequency-dependent self-energy, whose computational cost limits applications to complex materials. Here we introduce QSENet (Quasiparticle Self-Energy Network), a machine-learning framework that predicts the frequency-dependent real-space $GW$ self-energy from local atomic environments. An $E(3)$-equivariant network learns the quasiparticle-relevant real part directly at real frequencies, enabling quasiparticle corrections to be evaluated by projection onto each target structure's own Kohn--Sham states. Models trained on a small number of small-cell configurations for each material accurately reproduce $GW$ reference self-energy projections and quasiparticle bands for unseen structures, with mean absolute quasiparticle-energy errors of 8.7--33.9~meV. Direct $GW$ benchmarks on intermediate-size twisted cells further validate transfer beyond the training-cell sizes. The same models, without retraining, then enable state-dependent quasiparticle calculations in amorphous silicon and large moiré supercells, including a 1,876-atom twisted hexagonal boron nitride (hBN) bilayer. These calculations reveal that $GW$ corrections reduce or eliminate the energetic isolation of low-energy conduction bands predicted by density functional theory in twisted hBN, a qualitative change beyond a rigid scissor shift. Combined with separately learned screening, the framework also enables electron--hole excitation calculations in amorphous silicon and systematic convergence studies in large twisted bilayers. These otherwise costly studies reveal weak twist-angle dependence of exciton binding energies in both black phosphorus (BP) and hBN over the ranges examined.

\end{abstract}

\maketitle

Quasiparticle electronic structure determines the band energies, dispersions, and fundamental gaps relevant to photoemission, band alignment, and carrier injection and provides the single-particle basis for describing excitonic optical excitations through the Bethe--Salpeter equation (BSE) \cite{Golze2019,Onida2002,RohlfingLouie2000}. Obtaining quasiparticle energies generally requires many-body corrections to the Kohn--Sham (KS) spectrum. The $GW$ approximation, based on the one-electron Green function $G$ and screened Coulomb interaction $W$, provides these corrections by replacing the KS exchange-correlation potential with the nonlocal, frequency-dependent self-energy operator $\Sigma(\omega)$, where $\omega$ is a real frequency \cite{Golze2019,Onida2002,Hedin1965,HybertsenLouie1986,AryasetiawanGunnarsson1998}. However, evaluating this operator is computationally very demanding, with conventional plane-wave implementations requiring large dielectric matrices and slowly convergent sums over unoccupied states \cite{BrunevalGonze2008,Deslippe2012}. This computational burden restricts routine GW calculations to selected states and relatively small systems, limiting studies of quasiparticle spectra and excitonic optical excitations in complex solids such as disordered materials and large moiré systems.

Recently, machine learning (ML) has begun to change the cost landscape of electronic-structure calculations by learning electronic quantities in localized representations \cite{SchNOrb2019,DeepHE32023,HamGNN2023,DeepHHybrid2024}. For GW, models predict state-resolved quasiparticle energies or corrections, or symmetrized on-shell self-energy matrix elements through gauge-equivariant Bloch-state representations \cite{Caylak2021,Knosgaard2022,Fediai2023,Hou2024,Abdelghany2025,Zhang2026}. Other approaches learn static density-response matrices to accelerate screening or static effective quasiparticle Hamiltonians \cite{Zauchner2023,Gong2026}. Learning the dynamical self-energy offers a complementary route, retaining explicit frequency dependence for evaluating quasiparticle shifts and renormalization factors through projections onto target states. Such learning has been demonstrated for molecules, finite silicon nanoclusters, and periodic systems in localized orbital bases, using imaginary-frequency representations followed by analytic continuation to real frequencies \cite{Venturella2024,Dong2024,Venturella2025}. The accuracy of the resulting real-frequency predictions, however, depends on the adequacy of the chosen orbital subspace and the stability of analytic continuation \cite{Golze2019,Venturella2024,HuangGullLin2023}. Directly learning the real part of the two-point real-space self-energy kernel $\Sigma(\mathbf{r},\mathbf{r}',\omega)$ over the quasiparticle-relevant real-frequency window, on the other hand, offers an alternative, allowing corrections to be evaluated on independently computed electronic states without an auxiliary atomic-orbital representation of the learned operator or analytic continuation. Although nonlocal, this kernel can exhibit rapidly decaying spatial couplings in gapped systems, suggesting a compact real-space representation suitable for local learning \cite{Rojas1995,Rieger1999,Schindlmayr2000}. Nevertheless, it remains to be established whether this dynamical kernel can be learned from local atomic environments in small reference cells and used to accurately predict GW quasiparticle corrections in larger, structurally distinct solids.

Here we introduce the Quasiparticle Self-Energy Network (QSENet) to learn the real-space dynamical $GW$ self-energy for subsequent projection onto each target structure's KS states. We test its transfer across configurations and cell sizes against $GW$ references, then apply models trained on small crystalline cells to quasiparticle and optical excitations in large amorphous and moiré systems.

\begin{figure}[!t]
\centering
\includegraphics[width=\columnwidth]{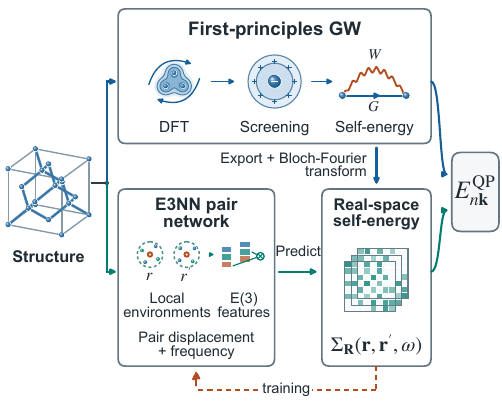}
\caption{Self-energy learning and projection in QSENet. First-principles GW self-energy matrices are transformed into real-space lattice blocks to provide training labels for an E(3)-equivariant neural network (E3NN). The predicted self-energy is projected onto the target KS states to obtain quasiparticle energies \(E_{n\mathbf{k}}^{\rm QP}\). The upper and lower paths denote reference GW calculations and QSENet predictions, respectively. The dashed arrow indicates training.}
\label{fig:workflow}
\end{figure}

We start from the \(GW\) self-energy operator before projection onto individual KS states. In the plane-wave reference calculations, its matrix elements at a fixed Bloch wave vector \(\mathbf{k}\) are

\begin{equation}\Sigma_{\mathbf{k};\mathbf{G}\mathbf{G}'}(\omega)=\langle\mathbf{k}+\mathbf{G}|\Sigma(\omega)|\mathbf{k}+\mathbf{G}'\rangle,\label{eq:reciprocal_kernel}\end{equation}

where $\omega$ is the real-frequency argument, $\mathbf{G},\mathbf{G}'$ are reciprocal-lattice vectors, and $|\mathbf{k} + \mathbf{G}\rangle$ denotes a plane wave normalized in the unit cell. Together, these elements form the self-energy matrix in the plane-wave basis at $\mathbf{k}$. However, the cell-dependent basis complicates the direct use of these matrix elements as common learning targets across structures. We therefore express the self-energy in terms of spatial point pairs by transforming these matrices into real-space lattice blocks using a consistent Bloch--Fourier phase convention:

\begin{equation}
\begin{aligned}
\Sigma_{\mathbf{R}}(\mathbf{r}_i,\mathbf{r}_j',\omega)
&=\frac{1}{N_{\mathbf{k}}\Omega}\sum_{\mathbf{k}\mathbf{G}\mathbf{G}'}
 e^{-\mathrm i\mathbf{k}\cdot(\mathbf{R}+\mathbf{r}_j'-\mathbf{r}_i)}
\\[-2pt]
&\quad e^{\mathrm i\mathbf{G}\cdot\mathbf{r}_i}\Sigma_{\mathbf{k};\mathbf{G}\mathbf{G}'}(\omega)e^{-\mathrm i\mathbf{G}'\cdot\mathbf{r}_j'},
\end{aligned}
\label{eq:k_to_r}
\end{equation}

where $N_{\mathbf{k}}$ is the number of points in the full, uniform, equally weighted k-point mesh, $\Omega$ is the unit-cell volume, $\mathbf{r}_{i}$ and $\mathbf{r}_{j}'$ are quadrature points within the reference cell, and $\mathbf{R}$ is a lattice translation vector. The indices $i,j$ label the integration points. Here, $\Sigma_{\mathbf{R}}(\mathbf{r}_{i},\mathbf{r}_{j}',\omega)$ denotes the real-space self-energy block coupling $\mathbf{r}_{i}$ in the reference cell to $\mathbf{R} + \mathbf{r}_{j}'$ in the translated cell. The reciprocal-vector sums resolve intracell coordinates, while the k sum resolves lattice translations within the supercell defined by the finite k-point mesh. Supplemental Material (SM) Section~\ref*{sec:supp_kernel} gives the detailed construction.

The above representation allows us to examine how the self-energy varies with the physical point-pair separation $d_{\mathbf{R}ij} = |\mathbf{R} + \mathbf{r}_{j}' - \mathbf{r}_{i}|$. In imaginary-time GW, the self-energy involves the pointwise product of $G$ and $W$ \cite{Rojas1995,Rieger1999}. For gapped systems, $G$ can exhibit the following schematic large-distance envelope at fixed nonzero imaginary time $\tau$:

\begin{equation}
 |G(\mathbf r,\mathbf r';\tau)|
 \lesssim A(\tau)s^{-\eta}e^{-\gamma s},\qquad \gamma>0,
 \label{eq:green_decay}
\end{equation}

where $s = |\mathbf{r} - \mathbf{r}'|$, $A(\tau)$ is a prefactor, $\eta$ is an algebraic exponent, and $\gamma^{- 1}$ is a decay length \cite{Schindlmayr2000,Kohn1996,HeVanderbilt2001}. If $W$ has an algebraic spatial tail, the product retains an exponential envelope, motivating truncation of the self-energy kernel beyond a finite point-pair separation.

We therefore numerically assess how spatial truncation affects projections of the real-frequency self-energy onto KS states. Specifically, we retain point pairs with $d_{\mathbf{R}ij} \leq r_{c}$, where $r_{c}$ is the spatial cutoff. For the tested semiconductors, the truncated kernels closely reproduce the self-energy projections obtained from the untruncated references, as detailed below, thus supporting a compact spatial representation of $\Sigma_{\mathbf R}(\mathbf r_i,\mathbf r_j',\omega)$. For the frequency dependence, the retained kernel's real part varies smoothly within the quasiparticle windows considered, allowing discrete real-frequency sampling (SM Sec.~\ref*{sec:supp_locality}).

The above numerical observations suggest a possible mapping from local atomic environments to the real part of the real-space self-energy kernel at specified spatial point pairs and frequencies. We then explore this mapping with an E(3)-equivariant network, taking the atomic environments around $\mathbf r_i$ and $\mathbf R+\mathbf r'_j$, their relative displacement, and frequency $\omega$ as inputs \cite{e3nn2022}. For training, the network is fitted to first-principles reference values of the real part of the self-energy kernel for many spatial point pairs at sampled frequencies in each structure. The predicted operator is tested by projection onto KS states. Separate models are trained for Si, hBN, and BP, with network parameters shared across structures within each material (SM Sec.~\ref*{sec:supp_architecture}).

Once trained, the network predicts real-space self-energy blocks, assembled into a sparse operator and projected onto the target structure's own KS states using the Bloch-phase convention of Eq.~\eqref{eq:k_to_r}. The resulting self-energy matrix elements and their frequency derivatives yield quasiparticle energy corrections and renormalization factors through the linearized quasiparticle equation [End Matter, Eqs.~\eqref{eq:projection}--\eqref{eq:qp_energy}]. Figure~\ref{fig:workflow} summarizes this learning and projection workflow. The predicted quasiparticle energies also support independent-particle and Bethe--Salpeter optical calculations, with the latter additionally requiring a screened interaction for the electron--hole kernel, which can be machine-learned separately as described below.

We first quantify spatial-truncation errors. In the silicon dataset, $r_{c} = 3$~\AA{} retains, on average, 99.9989\% of the squared Frobenius norm of the discretized real-part self-energy kernel. To assess the effect of truncation on quasiparticle energies, we compare bands 30--33 at $\Gamma$ in a 16-atom non-diamond silicon crystal: increasing $r_{c}$ from 1.5 to 3~\AA{} reduces the quasiparticle-energy mean absolute error (MAE) from 168.4 to 43.9~meV relative to energies obtained from the untruncated reference self-energy. The 3~\AA{} cutoff also preserves the main features of the quasiparticle band dispersion in diamond silicon (SM, Fig.~\ref*{fig:locality}). The residual errors reflect the finite representation of the self-energy operator, an issue also encountered in finite atomic-orbital representations \cite{Gong2026}. Nevertheless, increasing $r_{c}$ can reduce the spatial-truncation error. Based on these tests, we adopt $r_{c} = 3$~\AA{} for Si, 5~\AA{} for hBN and 4.62~\AA{} for black phosphorus, and evaluate learning errors against reference GW self-energies truncated at the same $r_{c}$ values as the learned operators.

\begin{figure}[t]
\centering
\includegraphics[width=\columnwidth]{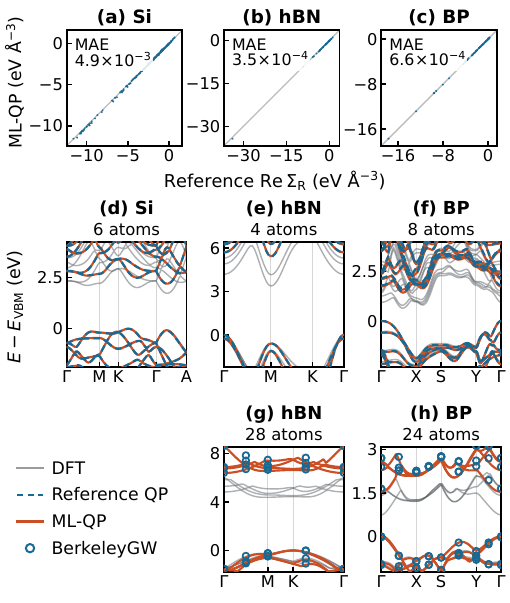}
\caption{Accuracy and size transfer of QSENet for Si, hBN, and BP. (a--c) Comparison of $\operatorname{Re}\Sigma_{\mathbf R}(\mathbf r_i,\mathbf r'_j,\omega)$ predicted by QSENet with the corresponding elements from first-principles $GW$ calculations at nonzero point-pair separations. MAEs are indicated in eV/\AA$^3$. (d--f) Comparisons of DFT, reference quasiparticle, and QSENet-predicted bands for unseen 6-atom Si, 4-atom hBN, and 8-atom BP test cells. (g,h) Transfer to 28-atom twisted hBN and 24-atom twisted BP, with direct $GW$ benchmarks at selected $k$ points. Gray, dashed blue, and solid orange curves denote DFT, reference quasiparticle bands, and QSENet predictions (ML-QP), respectively. Reference quasiparticle bands are obtained from $GW$ self-energies truncated at the same spatial cutoffs as the learned operators. Open circles denote quasiparticle energies calculated directly with BerkeleyGW. The VBM is set to zero separately for each method in each structure.}
\label{fig:benchmark}
\end{figure}

We next evaluate the learned operators on structures excluded from training. For silicon, the datasets comprise small cells of different crystal structures, while for hBN and BP, the datasets constitute configurations generated by interlayer sliding and atomic displacements. Training, validation, and test sets are detailed in SM Sec.~\ref*{sec:supp_labels}.

Figure~\ref{fig:benchmark} assesses prediction accuracy through real-space self-energy kernel values, KS-state projections, and quasiparticle bands. For held-out Si, hBN, and BP structures, the self-energy-element MAEs are $4.94\times10^{-3}$, $0.354\times10^{-3}$, and $0.659\times10^{-3}$ eV/\AA{}$^3$, respectively. The QSENet-predicted quasiparticle bands (ML-QP) closely reproduce reference band gaps and dispersions in all three materials, with MAEs in band energies of 8.70, 14.06, and 33.90~meV for Si, hBN, and BP, respectively, after each method's sampled valence-band maximum (VBM) is set to zero [Fig.~\ref{fig:benchmark}(d--f)]. In these small-cell tests, reference and learned $GW$ self-energy operators use identical material-specific spatial cutoffs, isolating learning errors within the retained representation. Together with the projection tests, these results demonstrate that models trained on few structures capture state-dependent quasiparticle corrections in unseen configurations.

To test transfer beyond the training-cell sizes, we compare ML-QP with direct BerkeleyGW calculations for 28-atom twisted hBN and 24-atom twisted BP [Fig.~\ref{fig:benchmark}(g,h)]. The respective quasiparticle-energy MAEs of 73.12~meV and 66.76~meV demonstrate sub-0.1-eV mean absolute accuracy beyond the training-cell sizes, including errors from both the real-space representation and model prediction. For numerical context, reported inter-code differences in $G_0W_0$ band gaps are 0.1--0.3~eV \cite{Azizi2025}. Beyond reproducing energy levels, QSENet captures the $GW$-induced reversal of the hBN conduction-state ordering: DFT places the lowest conduction state at $\Gamma$ above that at $M$, whereas direct $GW$ gives the opposite ordering. Capturing this reversal demonstrates that QSENet resolves state-dependent corrections beyond a rigid scissor shift.

\begin{figure}[t]
\centering
\includegraphics[width=\columnwidth]{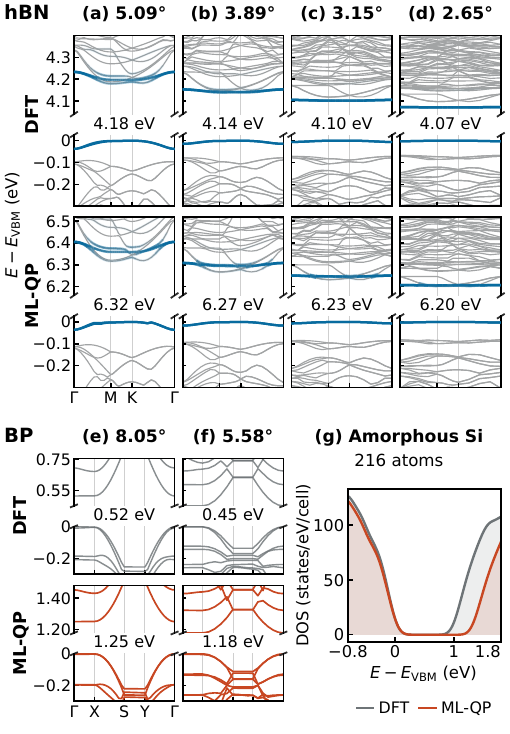}
\caption{Electronic structures of large moiré and amorphous supercells. (a--d) DFT and QSENet-predicted bands of rigid hBN bilayers at the indicated twist angles. (e,f) DFT (gray) and ML-QP (red) bands of rigid twisted BP bilayers. (g) Densities of states for 216-atom amorphous Si. Each method's VBM is set to zero for each structure.}
\label{fig:large_systems}
\end{figure}

Having benchmarked QSENet against direct $GW$ calculations for intermediate-size twisted cells, we apply the same models without retraining to large twisted bilayers of hBN and BP as well as 216-atom amorphous silicon (Fig.~\ref{fig:large_systems}).

For rigid twisted hBN, the ML-QP gap decreases gradually from 6.316~eV at $5.09^\circ$ to 6.202 eV at $2.65^\circ$ along the sampled $k$-path, compared with a decrease from 4.179~eV at $5.09^\circ$ to 4.071 eV at $2.65^\circ$ in DFT [Fig.~\ref{fig:large_systems}(a--d)]. These gaps are comparable in scale to the local $GW$ gaps of 6.19--6.63~eV for different stacking regions in bilayers at different twist angles \cite{Apelian2024}, although the different gap definitions and computational settings preclude a direct error comparison. Thus, the $GW$ corrections substantially increase the gap while preserving its modest change between $5.09^\circ$ and $2.65^\circ$. The narrow valence-edge doublet is isolated in DFT, consistent with previous studies \cite{Xian2019}, and remains isolated after the $GW$ corrections.

The conduction-band edge responds differently. Across all four twist angles, state-dependent $GW$ corrections change the relative band energies [Fig.~\ref{fig:large_systems}(a--d)]. At $5.09^\circ$, neither DFT nor ML-QP yields a clearly isolated conduction-edge group [Fig.~\ref{fig:large_systems}(a)]. At $3.89^\circ$, $3.15^\circ$ and $2.65^\circ$, the lowest conduction-band group is isolated in DFT, but its separation from higher bands is reduced in ML-QP [Fig.~\ref{fig:large_systems}(b--d)]. Zhao \emph{et al.}~likewise report an isolated lowest conduction-band group in DFT for $3.89^\circ$ twisted hBN \cite{Zhao2020}. These results show that state-dependent $GW$ corrections reshape the low-energy conduction-band structure, reducing or eliminating the DFT-predicted isolation beyond what a rigid scissor shift can describe.

For rigid twisted BP, the sampled path gaps increase from 0.517 to 1.251~eV at $8.05^\circ$ and from 0.454 to 1.180~eV at $5.58^\circ$ from DFT to ML-QP [Fig.~\ref{fig:large_systems}(e,f)]. For 216-atom amorphous Si, the crystalline-trained model increases the sampled gap from 1.043 to 1.375~eV. The corresponding density-of-states changes are shown in Fig.~\ref{fig:large_systems}(g).

We next combine QSENet quasiparticle energies with a separately learned static screened interaction (End Matter) to calculate electron--hole excitations within the BSE. The exciton binding energy $E_b$ is the difference between the direct quasiparticle continuum edge and the lowest BSE eigenvalue. We first benchmark six-atom crystalline Si, a perturbed four-atom hBN bilayer, and a laterally translated eight-atom BP bilayer against reference $GW$+BSE calculations, using identical $k$-point meshes and the same sets of valence and conduction bands for each structure. The reference binding energies are 0.106, 1.706, and 0.482~eV for Si, hBN, and BP, respectively, compared with 0.115, 1.709, and 0.487~eV from our calculations (SM Table~\ref*{tab:bse_reference_cells}).

Using the same self-energy models, we test 28-atom twisted hBN and 24-atom twisted BP, both larger than the corresponding training cells. With identical k-point meshes and band sets for each comparison, our binding energies are 2.027 and 0.636 eV, respectively, versus 2.020 and 0.594 eV from direct GW+BSE. Applied to 216-atom amorphous Si, the crystalline-trained Si model yields a binding energy of 0.095~eV, comparable in scale to the reported 0.13~eV photoluminescence-quenching activation energy \cite{Engemann1977}.

\begin{figure}[t]
\centering
\includegraphics[width=\columnwidth]{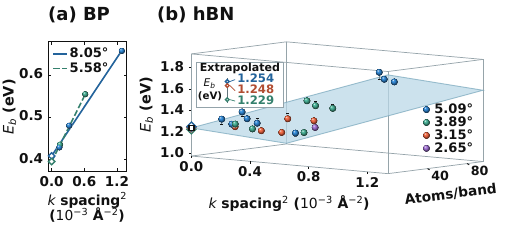}
\caption{Convergence and twist-angle dependence of exciton binding energies. (a) BP binding energies versus squared $k$-point spacing, with separate extrapolations for each angle. (b) Shared planar fit for hBN as a function of squared $k$-point spacing and $N_{\mathrm{atom}}/n_{\mathrm{vc}}$. In (a,b), the squared mesh spacing is $1/(N_kL)^2$. In (b), circles mark calculated energies, and vertical dotted segments connect them to short horizontal marks on the fitted plane. The enlarged energy scale gives the three independently extrapolated limits, colored by twist angle. Open diamonds mark the angle-specific extrapolated limits in both panels. The open square marks the shared limit in (b).}
\label{fig:optics}
\end{figure}

We next use the learned quasiparticle energies and screening to examine the twist-angle dependence of exciton binding in large moiré supercells without costly supercell $GW$ calculations. For rigid BP at $8.05^\circ$ and $5.58^\circ$, $\Gamma$-only binding energies of 0.66 and 0.55~eV are close to the 0.65 and 0.57~eV reported at $7.0^\circ$ and $5.3^\circ$ in Guo \emph{et al.}'s $\Gamma$-point time-dependent density functional theory (TDDFT) study \cite{Guo2023}. However, the difference in binding energy between the two twist angles decreases with finer $k$-point sampling. Within the tested range, the binding energies depend weakly on the number of included bands, allowing $k$-point extrapolation at a fixed band window (SM Table~\ref*{tab:bse_bp_windows}). At each angle we fit $E_b=E_b^\infty+B/(N_kL)^2$, where $N_k$ is the linear in-plane mesh size and $L$ is the geometric mean of the in-plane cell lengths. The fitted intercepts yield approximately 0.40~eV at both angles [Fig.~\ref{fig:optics}(a)]. Thus, $\Gamma$-only sampling exaggerates the twist-angle dependence in the BP structures studied here.

For rigid hBN, the binding energies depend appreciably on both $k$-point sampling and BSE band count. A shared planar fit, $E_b=E_b^\ast+B/(N_kL)^2+A N_{\mathrm{atom}}/n_{\mathrm{vc}}$, where $A$ and $B$ are fitting coefficients, $N_{\mathrm{atom}}$ is the supercell atom count, and $n_{\mathrm{vc}}$ is the nominal band count on each side of the gap, yields $E_b^\ast\approx 1.24$~eV as both inverse variables approach zero [Fig.~\ref{fig:optics}(b)]. Independent fits at $5.09^\circ$, $3.89^\circ$, and $3.15^\circ$ yield approximately 1.23--1.25~eV, supporting weak twist-angle dependence over this range [Fig.~\ref{fig:optics}(b)]. The $\Gamma$-only binding energy for the 1,876-atom bilayer at $2.65^\circ$ also agrees with the prediction of the three-angle fit to within 11 meV (SM Sec.~\ref*{sec:supp_hbn_bse_plane}).

Finally, at fixed spatial resolution, cutoff radius, and frequency sampling, QSENet self-energy generation scales linearly with system size, as does sparse operator projection for each target electronic state. For 216-atom amorphous Si, evaluating the self-energy at five frequencies, projecting it onto 800 states, and assembling the quasiparticle energies takes 78~s on one A800 GPU. The full job used 0.55 allocated CPU core-hours (timing conditions in SM Sec.~\ref*{sec:supp_efficiency}). For comparison, a reported $GW$ calculation for an 80-atom carbon nanotube requires approximately $10^5$ CPU hours \cite{Deslippe2012}. These results demonstrate the computational efficiency of QSENet for large-system quasiparticle calculations.

In conclusion, we have developed QSENet to learn the real part of the dynamical $GW$ self-energy in real space for periodic solids. Retaining spatial couplings and frequency dependence before projection allows the learned operator to act on each target structure's own electronic states. $GW$ benchmarks validate transfer across structures and cell sizes, supporting applications of small-cell-trained models to large amorphous and moiré systems without retraining. These calculations reveal that state-dependent corrections reshape the conduction-band edge of twisted hBN, reducing or eliminating the isolation predicted by DFT beyond what a rigid scissor shift can describe. Combined with separately learned screening, the framework enables systematic exciton calculations that reveal weak twist-angle dependence of binding energies in BP and hBN after accounting for numerical convergence over the ranges studied. QSENet thus enables investigation of the electronic and optical consequences of dynamical many-body corrections in structurally complex solids.

\textit{Acknowledgments}---We acknowledge support from the National Natural Science Foundation of China (Nos.~12188101 and 12474222), the National Key Research and Development Program of China (No.~2022YFA1404603), the Shanghai Science and Technology Program (No.~23JC1400903), the National Science and Technology Major Project for Quantum Science and Technology (No.~2024ZD0300102), and the Guangdong Major Project of Basic and Applied Basic Research (No.~2021B0301030005).

\begingroup
\linespread{0.96}\selectfont

\endgroup
\clearpage
\setcounter{equation}{0}
\renewcommand{\theequation}{A\arabic{equation}}
\renewcommand{\theHequation}{endmatter.A.\arabic{equation}}
\section*{End Matter}
\phantomsection\label{sec:endmatter_base}

\textit{Self-energy prediction and quasiparticle energies.---}The quantity learned by QSENet is the real part of the frequency-dependent self-energy, $\operatorname{Re}\Sigma_{\mathbf R}(\mathbf r,\mathbf r',\omega)$, coupling a point $\mathbf r$ in the reference cell to $\mathbf r'+\mathbf R$ in a translated cell. Here $\mathbf R$ is a lattice vector and $\omega$ is a real frequency expressed in energy units. For the nonmagnetic, spin-independent systems considered here, reciprocity identifies this real-space real part with the Hermitian self-energy that determines energy shifts (SM, Sec.~\ref*{sec:supp_kernel}).

The prediction uses the atomic arrangements around both points, their separation, and the DFT electron-number density $\rho(\mathbf r)$ and exchange-correlation potential energy $v_{xc}(\mathbf r)$ at each point. Frequency enters relative to the cell-average potential, $\omega-\overline v_{xc}$, where $\overline v_{xc}=\Omega^{-1}\int_{\Omega}v_{xc}(\mathbf r)\,d\mathbf r$ and $\Omega$ is the cell volume. The sampled DFT gap, further cell-averaged electronic quantities, and numerical calculation settings complete the inputs. Implemented with E3NN, the network uses spherical harmonics to describe the local atomic environments and combines them into a scalar self-energy respecting translations, rotations, and reflections. Averaging predictions for the two orders of the spatial arguments enforces reciprocity,
\begin{equation}
\Sigma_{\mathbf R}^{\mathrm{ML}}(\mathbf r,\mathbf r',\omega)
=\Sigma_{-\mathbf R}^{\mathrm{ML}}(\mathbf r',\mathbf r,\omega).
\label{eq:qpnet_exchange}
\end{equation}
The superscript ML identifies the learned real self-energy. Its parameters are fitted to first-principles self-energy values at sampled point pairs and frequencies. The loss combines equal weights of the mean absolute and mean squared normalized prediction errors. Each material has independently fitted parameters. The complete input definitions, spherical expansion, network, and fitting procedure are given in SM Sec.~\ref*{sec:supp_architecture}.

To obtain quasiparticle energies, we project the predicted self-energy onto the target KS states. For band $n$ and Bloch wave vector $\mathbf k$, write $\psi_{n\mathbf k}(\mathbf r)=e^{\mathrm i\mathbf k\cdot\mathbf r}u_{n\mathbf k}(\mathbf r)$, where $u_{n\mathbf k}$ is cell periodic and normalized to unity over the cell. Its real self-energy expectation value is
\begin{equation}
\begin{aligned}
\Sigma_{n\mathbf k}(\omega)
={}&\operatorname{Re}\sum_{(\mathbf R,i,j)\in E_c}\Delta V_i\Delta V_j\,
u_{n\mathbf k}^{*}(\mathbf r_i)\\
&\times e^{\mathrm i\mathbf k\cdot(\mathbf R+\mathbf r_j'-\mathbf r_i)}
\Sigma_{\mathbf R}^{\mathrm{ML}}(\mathbf r_i,\mathbf r_j',\omega)
u_{n\mathbf k}(\mathbf r_j').
\end{aligned}
\label{eq:projection}
\end{equation}
Here $i,j$ index real-space integration points, $\Delta V_i,\Delta V_j$ are their volume weights, and $E_c$ contains the triples $(\mathbf R,i,j)$ with $|\mathbf R+\mathbf r_j'-\mathbf r_i|\le r_c$, where $r_c$ is the self-energy cutoff. The symbol $*$ denotes complex conjugation and $\operatorname{Re}$ the real part. For a uniform grid of $N_g$ points, $\Delta V_i=\Delta V_j=\Omega/N_g$.

The linearized quasiparticle equation gives
\begin{equation}
E_{n\mathbf k}^{\QP}=\epsilon_{n\mathbf k}^{\KS}
+Z_{n\mathbf k}\big[\Sigma_{n\mathbf k}(\epsilon_{n\mathbf k}^{\KS})-V_{xc,n\mathbf k}\big].
\label{eq:qp_energy}
\end{equation}
The superscripts QP and KS denote quasiparticle and KS quantities. $E_{n\mathbf k}^{\QP}$ and $\epsilon_{n\mathbf k}^{\KS}$ are the corresponding energies, $V_{xc,n\mathbf k}=\langle\psi_{n\mathbf k}|v_{xc}|\psi_{n\mathbf k}\rangle$ is the exchange-correlation potential expectation value, and
\begin{equation}
Z_{n\mathbf k}=\left[1-\left.
\frac{\partial\Sigma_{n\mathbf k}(\omega)}{\partial\omega}
\right|_{\omega=\epsilon_{n\mathbf k}^{\KS}}\right]^{-1}
\label{eq:qp_renormalization}
\end{equation}
is the quasiparticle renormalization factor. The derivative is evaluated at the KS energy. All energies and potentials share the same DFT energy reference. The Supplemental Material specifies frequency interpolation (Sec.~\ref*{sec:supp_frequency}) and the treatment of degenerate subspaces (Sec.~\ref*{sec:supp_reinsertion}).

\textit{Local polarizability and screened interaction.---}The static screened Coulomb interaction $W$ is obtained by learning the local electronic polarizability and coupling it through the bare Coulomb interaction $v$. We denote the effective static irreducible density-response function by $\Pi_{\rm eff}(\mathbf r,\mathbf r')$. It relates the induced electron-number density $\delta n$ to a perturbation of the total one-electron potential energy $\delta V_{\rm tot}$:
\begin{equation}
\delta n(\mathbf r)=\int d\mathbf r'\,
\Pi_{\rm eff}(\mathbf r,\mathbf r')\delta V_{\rm tot}(\mathbf r').
\label{eq:ml_response_definition}
\end{equation}
Here $\delta$ denotes a first-order change about the ground state. The total potential contains the applied perturbation and the Hartree potential induced by $\delta n$. Thus $\Pi_{\rm eff}(\mathbf r,\mathbf r')$ measures how electrons at $\mathbf r$ respond to a potential change at $\mathbf r'$.

Around atom $A$ at position $\mathbf R_A$, introduce real density-deformation functions $g_{A\mu}(\mathbf r)$ with $\int g_{A\mu}(\mathbf r)\,d\mathbf r=0$. The index $\mu$ labels their shapes and spatial widths. First derivatives of Gaussians describe dipolar deformations; higher derivatives provide more structured neutral deformations. Write the induced density as $\delta n(\mathbf r)=\sum_{A\mu}p_{A\mu}g_{A\mu}(\mathbf r)$, where $p_{A\mu}$ is the amplitude of a deformation. Its response to the total potential is
\begin{equation}
p_{A\mu}=-\sum_\nu\alpha_{A,\mu\nu}
\int d\mathbf r\,g_{A\nu}(\mathbf r)\delta V_{\rm tot}(\mathbf r).
\label{eq:ml_deformation_response}
\end{equation}
The index $\nu$ runs over the same deformation functions as $\mu$. The real symmetric matrix $\alpha_A$, with entries $\alpha_{A,\mu\nu}$, is the atom's generalized polarizability: a potential acting on deformation $\nu$ induces amplitude $\mu$. Its eigenvalues are constrained to be nonnegative, giving the negative static density response appropriate to an electronic potential-energy perturbation. Combining Eqs.~\eqref{eq:ml_response_definition} and \eqref{eq:ml_deformation_response} yields
\begin{equation}
\Pi_{\rm eff}(\mathbf r,\mathbf r')=
-\sum_{A\mu\nu}g_{A\mu}(\mathbf r)\alpha_{A,\mu\nu}g_{A\nu}(\mathbf r').
\label{eq:ml_polarizability}
\end{equation}
The atom sum includes periodic images. The neutral functions conserve the total electron number. Their normalization gives $g$ units of inverse volume, dimensionless amplitudes $p$, and $\alpha$ units of inverse energy.

One polarizability matrix is fitted for each element. For an atom in a particular structure, the element matrix is rotated into the orientations defined by its local bonds and averaged with geometrical weights. This gives $\alpha_A$ in the crystal frame while preserving its symmetry and nonnegative eigenvalues. Atomic positions, chemical identities, and the cell determine these orientations and the Fourier transforms of the deformation functions. The basis and rotation average are specified in SM Sec.~\ref*{sec:supp_dielectric_models}.

For momentum transfer $\mathbf q$, let $\Pi_{\rm eff}(\mathbf q)$ be the matrix of this response in normalized plane waves $e^{\mathrm i(\mathbf q+\mathbf G)\cdot\mathbf r}/\sqrt\Omega$, indexed by reciprocal vectors $\mathbf G$. With $v(\mathbf q)$ the bare Coulomb matrix for the chosen periodic or slab boundary conditions, the static screened interaction is
\begin{equation}
W(\mathbf q)=
\big[I-v(\mathbf q)\Pi_{\rm eff}(\mathbf q)\big]^{-1}v(\mathbf q),
\label{eq:ml_W_dyson}
\end{equation}
where $I$ is the identity matrix in the retained plane-wave basis. This is the static Dyson equation: induced electronic polarization screens the applied Coulomb field. Coulomb coupling and the matrix inverse generate the long-range screened interaction from the local polarizabilities. The element matrices are fitted to first-principles static screening calculations; the reciprocal basis and Coulomb boundary conditions are shared by reference and prediction.

In the BSE, $W$ supplies the screened direct electron--hole interaction, and $v$ supplies exchange \cite{RohlfingLouie2000}. KS orbitals define the valence-to-conduction transitions, and QSENet energies determine their independent-particle excitation energies. Together these quantities define the excitonic Hamiltonian used for the optical calculations.


\begin{thebibliography}{99}
\raggedright
\setlength{\rightskip}{5pt plus 1fil}

\bibitem{Golze2019}
D. Golze, M. Dvorak, and P. Rinke, ``The $GW$ compendium: A practical guide to
theoretical photoemission spectroscopy,'' \emph{Front. Chem.} \textbf{7}, 377 (2019).
\href{https://doi.org/10.3389/fchem.2019.00377}{doi:10.3389/fchem.2019.00377}.

\bibitem{Onida2002}
G. Onida, L. Reining, and A. Rubio, ``Electronic excitations: density-functional versus
many-body Green's-function approaches,'' \emph{Rev. Mod. Phys.} \textbf{74}, 601 (2002).
\href{https://doi.org/10.1103/RevModPhys.74.601}{doi:10.1103/RevModPhys.74.601}.

\bibitem{RohlfingLouie2000}
M. Rohlfing and S. G. Louie, ``Electron-hole excitations and optical spectra from first
principles,'' \emph{Phys. Rev. B} \textbf{62}, 4927 (2000).
\href{https://doi.org/10.1103/PhysRevB.62.4927}{doi:10.1103/PhysRevB.62.4927}.

\bibitem{Hedin1965}
L. Hedin, ``New method for calculating the one-particle Green's function with application
to the electron-gas problem,'' \emph{Phys. Rev.} \textbf{139}, A796 (1965).
\href{https://doi.org/10.1103/PhysRev.139.A796}{doi:10.1103/PhysRev.139.A796}.

\bibitem{HybertsenLouie1986}
M. S. Hybertsen and S. G. Louie, ``Electron correlation in semiconductors and insulators:
Band gaps and quasiparticle energies,'' \emph{Phys. Rev. B} \textbf{34}, 5390 (1986).
\href{https://doi.org/10.1103/PhysRevB.34.5390}{doi:10.1103/PhysRevB.34.5390}.

\bibitem{AryasetiawanGunnarsson1998}
F. Aryasetiawan and O. Gunnarsson, ``The $GW$ method,''
\emph{Rep. Prog. Phys.} \textbf{61}, 237 (1998).
\href{https://doi.org/10.1088/0034-4885/61/3/002}{doi:10.1088/0034-4885/61/3/002}.

\bibitem{BrunevalGonze2008}
F. Bruneval and X. Gonze, ``Accurate $GW$ self-energies in a plane-wave basis using only
a few empty states: Towards large systems,'' \emph{Phys. Rev. B} \textbf{78}, 085125 (2008).
\href{https://doi.org/10.1103/PhysRevB.78.085125}{doi:10.1103/PhysRevB.78.085125}.

\bibitem{Deslippe2012}
J. Deslippe, G. Samsonidze, D. A. Strubbe, M. Jain, M. L. Cohen, and S. G. Louie,
``BerkeleyGW: A massively parallel computer package for the calculation of the quasiparticle
and optical properties of materials and nanostructures,''
\emph{Comput. Phys. Commun.} \textbf{183}, 1269 (2012).
\href{https://doi.org/10.1016/j.cpc.2011.12.006}{doi:10.1016/j.cpc.2011.12.006}.

\bibitem{SchNOrb2019}
K. T. Sch\"utt, M. Gastegger, A. Tkatchenko, K.-R. M\"uller, and R. J. Maurer,
``Unifying machine learning and quantum chemistry with a deep neural network for molecular
wavefunctions,'' \emph{Nat. Commun.} \textbf{10}, 5024 (2019).
\href{https://doi.org/10.1038/s41467-019-12875-2}{doi:10.1038/s41467-019-12875-2}.

\bibitem{DeepHE32023}
X. Gong, H. Li, N. Zou, R. Xu, W. Duan, and Y. Xu, ``General framework for E(3)-equivariant neural network
representation of density functional theory Hamiltonian,''
\emph{Nat. Commun.} \textbf{14}, 2848 (2023).
\href{https://doi.org/10.1038/s41467-023-38468-8}{doi:10.1038/s41467-023-38468-8}.

\bibitem{HamGNN2023}
Y. Zhong, H. Yu, M. Su, X. Gong, and H. Xiang, ``Transferable equivariant graph neural networks for the
Hamiltonians of molecules and solids,'' \emph{npj Comput. Mater.} \textbf{9}, 182 (2023).
\href{https://doi.org/10.1038/s41524-023-01130-4}{doi:10.1038/s41524-023-01130-4}.

\bibitem{DeepHHybrid2024}
Z. Tang, H. Li, P. Lin, X. Gong, G. Jin, L. He, H. Jiang, X. Ren, W. Duan, and Y. Xu, ``A deep equivariant neural network approach for efficient hybrid density functional calculations,'' \emph{Nat. Commun.} \textbf{15}, 8815 (2024).
\href{https://doi.org/10.1038/s41467-024-53028-4}{doi:10.1038/s41467-024-53028-4}.

\bibitem{Caylak2021}
O. \c{C}aylak and B. Baumeier, ``Machine learning of quasiparticle energies in molecules
and clusters,'' \emph{J. Chem. Theory Comput.} \textbf{17}, 4891 (2021).
\href{https://doi.org/10.1021/acs.jctc.1c00520}{doi:10.1021/acs.jctc.1c00520}.

\bibitem{Knosgaard2022}
N. R. Kn{\o}sgaard and K. S. Thygesen, ``Representing individual electronic states for
machine learning $GW$ band structures of 2D materials,''
\emph{Nat. Commun.} \textbf{13}, 468 (2022).
\href{https://doi.org/10.1038/s41467-022-28122-0}{doi:10.1038/s41467-022-28122-0}.

\bibitem{Fediai2023}
A. Fediai, P. Reiser, J. E. Olivares Pe\~na, W. Wenzel, and P. Friederich,
``Interpretable delta-learning of $GW$ quasiparticle energies from GGA-DFT,''
\emph{Mach. Learn.: Sci. Technol.} \textbf{4}, 035045 (2023).
\href{https://doi.org/10.1088/2632-2153/acf545}{doi:10.1088/2632-2153/acf545}.

\bibitem{Hou2024}
B. Hou, J. Wu, and D. Y. Qiu, ``Unsupervised representation learning of Kohn--Sham states
and consequences for downstream predictions of many-body effects,''
\emph{Nat. Commun.} \textbf{15}, 9481 (2024).
\href{https://doi.org/10.1038/s41467-024-53748-7}{doi:10.1038/s41467-024-53748-7}.

\bibitem{Abdelghany2025}
R. A. Abdelghany, C.-E. Hsu, H.-C. Hsueh, Y.-H. Tsai, and M.-C. Chung,
``High-throughput $GW$ calculations via machine learning,'' \href{https://arxiv.org/abs/2505.02421}{arXiv:2505.02421} (2025).

\bibitem{Zhang2026}
C. Zhang, X. Xu, B. Hou, and D. Y. Qiu, ``$U(1)$ Gauge-Equivariant Representation Learning of Bloch States,'' \href{https://arxiv.org/abs/2609.30845}{arXiv:2609.30845} (2026).

\bibitem{Zauchner2023}
M. G. Zauchner, A. P. Horsfield, and J. Lischner, ``Accelerating $GW$ calculations
through machine-learned dielectric matrices,''
\emph{npj Comput. Mater.} \textbf{9}, 184 (2023).
\href{https://doi.org/10.1038/s41524-023-01136-y}{doi:10.1038/s41524-023-01136-y}.

\bibitem{Gong2026}
X. Gong, Z. Tang, W. Kim, Y. Li, W. Duan, Y. Xu, and S. G. Louie, ``Deep Learning GW Quasiparticle Hamiltonians for Many-Body Excited-State Electronic Structure at Scale,'' \href{https://arxiv.org/abs/2609.36962}{arXiv:2609.36962} (2026).

\bibitem{Venturella2024}
C. Venturella, C. Hillenbrand, J. Li, and T. Zhu, ``Machine Learning Many-Body Green's Functions for Molecular Excitation Spectra,'' \emph{J. Chem. Theory Comput.} \textbf{20}, 143--154 (2024).
\href{https://doi.org/10.1021/acs.jctc.3c01146}{doi:10.1021/acs.jctc.3c01146}.

\bibitem{Dong2024}
X. Dong, E. Gull, and L. Wang, ``Equivariant neural network for Green's functions of molecules and materials,'' \emph{Phys. Rev. B} \textbf{109}, 075112 (2024).
\href{https://doi.org/10.1103/PhysRevB.109.075112}{doi:10.1103/PhysRevB.109.075112}.

\bibitem{Venturella2025}
C. Venturella, J. Li, C. Hillenbrand, X. Leyva Peralta, J. Liu, and T. Zhu,
``Unified deep learning framework for many-body quantum chemistry via Green's functions,''
\emph{Nat. Comput. Sci.} \textbf{5}, 502--513 (2025).
\href{https://doi.org/10.1038/s43588-025-00810-z}{doi:10.1038/s43588-025-00810-z}.

\bibitem{HuangGullLin2023}
Z. Huang, E. Gull, and L. Lin, ``Robust analytic continuation of Green's functions via projection, pole estimation, and semidefinite relaxation,'' \emph{Phys. Rev. B} \textbf{107}, 075151 (2023).
\href{https://doi.org/10.1103/PhysRevB.107.075151}{doi:10.1103/PhysRevB.107.075151}.

\bibitem{Rojas1995}
H. N. Rojas, R. W. Godby, and R. J. Needs, ``Space-time method for ab initio calculations
of self-energies and dielectric response functions of solids,''
\emph{Phys. Rev. Lett.} \textbf{74}, 1827 (1995).
\href{https://doi.org/10.1103/PhysRevLett.74.1827}{doi:10.1103/PhysRevLett.74.1827}.

\bibitem{Rieger1999}
M. M. Rieger, L. Steinbeck, I. D. White, H. N. Rojas, and R. W. Godby,
``The $GW$ space-time method for the self-energy of large systems,''
\emph{Comput. Phys. Commun.} \textbf{117}, 211 (1999).
\href{https://doi.org/10.1016/S0010-4655(98)00174-X}{doi:10.1016/S0010-4655(98)00174-X}.

\bibitem{Schindlmayr2000}
A. Schindlmayr, ``Decay properties of the one-particle Green function in real space and
imaginary time,'' \emph{Phys. Rev. B} \textbf{62}, 12573 (2000).
\href{https://doi.org/10.1103/PhysRevB.62.12573}{doi:10.1103/PhysRevB.62.12573}.

\bibitem{Kohn1996}
W. Kohn, ``Density functional and density matrix method scaling linearly with the number
of atoms,'' \emph{Phys. Rev. Lett.} \textbf{76}, 3168 (1996).
\href{https://doi.org/10.1103/PhysRevLett.76.3168}{doi:10.1103/PhysRevLett.76.3168}.

\bibitem{HeVanderbilt2001}
L. He and D. Vanderbilt, ``Exponential decay properties of Wannier functions and related
quantities,'' \emph{Phys. Rev. Lett.} \textbf{86}, 5341 (2001).
\href{https://doi.org/10.1103/PhysRevLett.86.5341}{doi:10.1103/PhysRevLett.86.5341}.

\bibitem{e3nn2022}
M. Geiger and T. Smidt, ``e3nn: Euclidean neural networks,'' \href{https://arxiv.org/abs/2207.09453}{arXiv:2207.09453} (2022).

\bibitem{Azizi2025}
M. Azizi, F. A. Delesma, M. Giantomassi, D. Zavickis, M. Kuisma, \emph{et al.},
``Precision benchmarks for solids: $G_0W_0$ calculations with different basis sets,''
\emph{Comput. Mater. Sci.} \textbf{250}, 113655 (2025).
\href{https://doi.org/10.1016/j.commatsci.2024.113655}{doi:10.1016/j.commatsci.2024.113655}.

\bibitem{Apelian2024}
A. Apelian, A. Canestraight, S. Liu, and V. Vl{\v{c}}ek, ``Delocalization of Quasiparticle Moir\'e States in Twisted Bilayer hBN,'' \emph{Nano Lett.} \textbf{24}, 11882--11888 (2024).
\href{https://doi.org/10.1021/acs.nanolett.4c03030}{doi:10.1021/acs.nanolett.4c03030}.

\bibitem{Xian2019}
L. Xian, D. M. Kennes, N. Tancogne-Dejean, M. Altarelli, and A. Rubio, ``Multiflat Bands and Strong Correlations in Twisted Bilayer Boron Nitride: Doping-Induced Correlated Insulator and Superconductor,'' \emph{Nano Lett.} \textbf{19}, 4934--4940 (2019).
\href{https://doi.org/10.1021/acs.nanolett.9b00986}{doi:10.1021/acs.nanolett.9b00986}.

\bibitem{Zhao2020}
X.-J. Zhao, Y. Yang, D.-B. Zhang, and S.-H. Wei, ``Formation of Bloch Flat Bands in Polar Twisted Bilayers without Magic Angles,'' \emph{Phys. Rev. Lett.} \textbf{124}, 086401 (2020).
\href{https://doi.org/10.1103/PhysRevLett.124.086401}{doi:10.1103/PhysRevLett.124.086401}.

\bibitem{Engemann1977}
D. Engemann and R. Fischer, ``Photoluminescence in amorphous silicon,'' \emph{Phys. Status Solidi B} \textbf{79}, 195--202 (1977).
\href{https://doi.org/10.1002/pssb.2220790120}{doi:10.1002/pssb.2220790120}.

\bibitem{Guo2023}
H. Guo, X. Zhang, and G. Lu,
  ``Pseudo-heterostructure and condensation of 1D moir\'e excitons
  in twisted phosphorene bilayers,''
  \emph{Sci. Adv.} \textbf{9}, eadi5404 (2023).
  \href{https://doi.org/10.1126/sciadv.adi5404}
  {doi:10.1126/sciadv.adi5404}.

\fussy
\end{thebibliography}
\end{document}